\documentclass[11pt,a4paper]{article}
\usepackage[T1]{fontenc}
\usepackage[utf8]{inputenc}
\usepackage{amsmath,amssymb,amsthm}
\usepackage[margin=28mm]{geometry}
\usepackage{booktabs}
\usepackage[hidelinks]{hyperref}
\newcounter{result}
\newcommand{\result}[2]{\refstepcounter{result}\par\medskip\noindent\textit{Result \theresult\ (#1).}\label{#2}\ } 
\newcommand{\finishresult}{\par\smallskip}

\newcommand{\LC}{\widetilde{\nabla}}
\newcommand{\Ric}{\widetilde{R}}
\newcommand{\Ein}{\widetilde{G}}
\newcommand{\dd}{d}
\newcommand{\Tr}{\operatorname{tr}}
\newcommand{\Hol}{\mathcal H}
\newcommand{\E}{\mathcal E}
\newcommand{\F}{\mathcal F}
\newcommand{\R}{\mathbb R}
\newcommand{\T}{\mathbb T}
\newcommand{\cC}{\mathcal C}
\newcommand{\va}{\mathcal V_{\mathrm{aff}}}
\title{Global holonomy, affine volume and dynamical sector selection in teleparallel gravity}
\author{Ertan K\"ok\\[3pt]
\small Computational and Gravitational Physics Laboratory,\\
\small Department of Physics, Faculty of Science, Pamukkale University, Denizli, T\"urkiye\\
\small E-mail: \texttt{ekok@pau.edu.tr}}
\date{}
\begin{document}
December 12, 2026
\maketitle
\begin{abstract}
We investigate the role of global holonomy in the variational formulation of symmetric and general teleparallel gravity. After summarizing the metric-affine geometry in the language of exterior algebra, we consider a class of Lagrangians in which the non-Riemannian content enters through the trace of non-metricity. We show that the periods of this closed 1-form determine the determinant of linear holonomy. Then we derive the connection equations and determine the space of scalar variations induced by compactly supported generators of connection pullbacks. In symmetric teleparallel geometry the space of induced scalar primitives has codimension one in the compactly supported test-function space for trivial determinant holonomy and zero otherwise. We relate the missing variation to a normalized affine volume and show that a non-vanishing integration constant is allowed only in the trivial determinant sector with appropriate boundary data. We extend the construction to finite deformations and compare it with general teleparallel geometry. Finally, we give explicit realizations on compact flat spatial manifolds and some exact cosmological solutions, and exhibit a global obstruction to the integrability of linearized solutions.
\end{abstract}

\section{Introduction}\label{sec:intro}
In general relativity (GR) the gravitational field is described in terms of the Riemannian curvature of space-time. Alternatively, one can formulate the same local metric field equations in the metric teleparallel, symmetric teleparallel or general teleparallel geometry by using the corresponding GR-equivalent Lagrangians \cite{trinity,coincident,general}. In the latter formulations the full curvature vanishes, whereas the non-Riemannian content of the geometry is described by torsion and/or non-metricity. The distinction between these geometries is important when one modifies the GR-equivalent Lagrangian. In fact, even before such a modification, the equivalence of local metric field equations does not establish the equivalence of the global affine structures.

A flat connection admits a parallel frame locally. However, it does not necessarily admit a single-valued parallel frame over the whole manifold. Likewise, the vanishing of both the curvature and the torsion allows one to introduce coordinates in which the connection coefficients vanish locally, but those coordinates need not constitute a global coordinate system. The equivalence of teleparallel formulations on space-times with nontrivial topology was raised as an open question in Ref.~\cite{jarv}; the interpretation of their equivalence has also been discussed in Ref.~\cite{mulder}. The different variational procedures corresponding to the teleparallel constraints are investigated in Ref.~\cite{hohmann}. Accordingly, the following question motivates us to do this work: Can the global holonomy of a curvature-free connection affect the variational field equations of a modified theory of gravity, even when its local Lagrangian is left unchanged?

We find it convenient to investigate this question by considering the trace of the non-metricity 1-form. This trace is closed in a curvature-free geometry. Therefore it can be represented locally by the exterior derivative of a scalar. In the symmetric teleparallel case the resulting local scalar-tensor formulation, including a potential whose coefficient appears as an integration constant, has been studied in Ref.~\cite{bello}. The scalar-tensor correspondence has its antecedents in theories invariant under transverse diffeomorphisms \cite{lopez2011}. Ref.~\cite{bello} also discusses more general functions of the scalar kinetic term and configurations with a spatial scalar gradient. The interpretation of the global mode and the local degrees of freedom requires some care \cite{golovnev,ganz}. Here we do not aim to rederive these known results as a new local theory. Rather, we ask whether the scalar primitive and its integration constant can be defined consistently when the locally affine coordinates are related through nontrivial transition functions. In particular, we shall distinguish the flat connections with trivial determinant holonomy from those with nontrivial determinant holonomy. We show that the codimension of the space of scalar primitives generated by compactly supported connection pullbacks changes from one to zero as the determinant character becomes nontrivial. Consequently, the integration constant of Ref.~\cite{bello} must vanish in the nontrivial determinant sector. Furthermore, we characterize the corresponding finite trace deformations and distinguish the boundary prescription fixing the affine volume from that fixing only the connection on boundary collars. These global results, together with the comparison with general teleparallel geometry and an explicit obstruction to the integrability of linearized solutions across sectors, constitute the main content of the present work.

The plan of our paper is as follows. Since our work is based mainly on geometry and exterior algebra, we summarize the relevant mathematical preliminaries in Section~\ref{sec:geometry}. In Section~\ref{sec:variation} we specify the Lagrangian and obtain the variational field equations for the symmetric and general teleparallel constraints. Then in Section~\ref{sec:selection} we investigate the global structure of the variations, including finite deformations and the role of affine volume. We construct connections on compact flat cosmological slices in Section~\ref{sec:realize}. In Section~\ref{sec:cosmo} we give some classes of exact solutions and discuss the integrability of perturbations changing the holonomy. Finally, we collect and discuss our results in Section~\ref{sec:discussion}.

\section{Metric affine geometry}\label{sec:geometry}
The triple $(M,g,\nabla)$ defines a metric-affine geometry, where $M$ is a smooth, connected and orientable $n$-dimensional manifold, $g$ is a symmetric non-degenerate covariant metric tensor, and $\nabla$ is the full (affine) connection. We work with Lorentzian signature $(-,+,\ldots,+)$ and take $n=4$ in the cosmological applications. We formulate the geometrical quantities primarily in the language of exterior algebra, using the conventions of Refs.~\cite{pala2021,adak2025}. Let $\{dx^\mu\}$ and $\{\partial_\mu\}$ denote the coordinate coframe and its dual frame, respectively. The metric-orthonormal coframe $e^a$ and the frame $X_a$ are related to the coordinate ones by
\begin{subequations}\label{eq:frames}
\begin{align}
 e^a&=h^a{}_\mu dx^\mu, & X_a&=(h^{-1})^\mu{}_a\partial_\mu,\\
 g&=g_{\mu\nu}dx^\mu\otimes dx^\nu=\eta_{ab}e^a\otimes e^b, & e^a(X_b)&=\delta^a_b,\\
 \omega^a{}_b&=h^a{}_\mu\widehat\omega^\mu{}_\nu(h^{-1})^\nu{}_b
     +h^a{}_\mu d(h^{-1})^\mu{}_b .
\end{align}
\end{subequations}
Here $\eta_{ab}=\mathrm{diag}(-1,1,\ldots,1)$, $h^a{}_\mu$ are the $n$-bein components, $\omega^a{}_b$ is the full connection 1-form in the orthonormal frame, and $\widehat\omega^\rho{}_\nu=\Gamma^\rho{}_{\mu\nu}dx^\mu$ is the corresponding coordinate connection 1-form. We use $\nabla_\mu v^\rho=\partial_\mu v^\rho+\Gamma^\rho{}_{\mu\nu}v^\nu$. The orientation is fixed by the Hodge map, $\mu:=\mathord{\ast}1=e^0\wedge\cdots\wedge e^{n-1}$. We use $\iota_a\equiv\iota_{X_a}$ for the interior product, $\iota_a e^b=\delta_a^b$, and the abbreviation $e^{ab\cdots}=e^a\wedge e^b\wedge\cdots$. If $M$ has a smooth boundary, we use variations supported compactly in its connected interior $M^\circ$, unless otherwise stated.

Equivalently, a metric-affine geometry is characterized by the triple $(Q_{ab},T^a,R^a{}_b)$, which is defined by the Cartan structure equations,
\begin{subequations}\label{eq:cartan}
\begin{align}
 Q_{ab}&:=-\tfrac12 D\eta_{ab}=\omega_{(ab)},\\
 T^a&:=De^a=de^a+\omega^a{}_b\wedge e^b,\\
 R^a{}_b&:=d\omega^a{}_b+\omega^a{}_c\wedge\omega^c{}_b.
\end{align}
\end{subequations}
Here $d$ and $D$ denote the exterior derivative and covariant exterior derivative, respectively. As usual, parentheses and brackets stand for symmetrization and antisymmetrization over the enclosed indices. The first equation is written with the factor $-1/2$ so that the symmetric part of the connection in the orthonormal frame is just the non-metricity 1-form. The Bianchi identities are
\begin{subequations}\label{eq:bianchiids}
\begin{align}
 DQ_{ab}&=R_{(ab)},\\
 DT^a&=R^a{}_b\wedge e^b,\\
 DR^a{}_b&=0.
\end{align}
\end{subequations}
We recall that $D\eta_{ab}=-2Q_{ab}$, $D\eta^{ab}=2Q^{ab}$ and $D\delta^a_b=0$, although the ordinary exterior derivatives of all three constant matrices vanish. Thus index raising and lowering must be performed with care in expressions containing $D$. The full connection is decomposed as $\omega^a{}_b=\widetilde\omega^a{}_b+L^a{}_b$, where $\widetilde\omega^a{}_b$ is the Levi-Civita connection satisfying $de^a+\widetilde\omega^a{}_b\wedge e^b=0$, and $L^a{}_b$ is the distortion 1-form. In what follows we put a tilde over Riemannian quantities. The curvature-free case $R^a{}_b=0$ with unrestricted $T^a$ and $Q_{ab}$ is called general teleparallel geometry (GT), whereas imposing $T^a=0$ in addition gives symmetric teleparallel geometry (ST).

\subsection{Non-metricity trace and determinant holonomy}
Throughout this work the first trace of the non-metricity is particularly important. In our convention it is $Q:=\eta^{ab}Q_{ab}=\omega^a{}_a$. For comparison with the local scalar formulation, we introduce the auxiliary 1-form $W:=-Q$. Thus if the component convention $Q^{\rm comp}_{\alpha\mu\nu}:=\nabla_\alpha g_{\mu\nu}$ is used, one has
\begin{equation}\label{eq:W}
 W=-Q=\tfrac12g^{\mu\nu}Q^{\rm comp}_{\alpha\mu\nu}dx^\alpha .
\end{equation}
It is worthwhile to emphasize the minus sign: $Q_{ab}$ here has the convention of the first Cartan equation, not that of $Q^{\rm comp}_{\alpha\mu\nu}$. In particular $Q\wedge\mathord{\ast}Q=W\wedge\mathord{\ast}W$. Using the transformation of the connection in \eqref{eq:frames}, we find in the coordinate coframe
\begin{equation}\label{eq:trace}
 W=d\ln\sqrt{|g|}-\Tr\widehat\omega,\qquad \nabla\mu=W\otimes\mu .
\end{equation}
Although the two terms of the first relation depend on the coordinate frame, their difference is a globally defined 1-form. On taking the trace of the curvature equation, the quadratic connection term vanishes. Hence
\begin{equation}\label{eq:closedtrace}
 dQ=\Tr R=0,\qquad dW=-\Tr R=0.
\end{equation}
This relation is valid irrespective of the torsion. Accordingly, $Q$ (and $W$) is locally exact in both teleparallel geometries. It need not be exact globally.

Let $\gamma$ be a closed curve based at $p\in M$, and let $\Hol_\gamma:T_p M\rightarrow T_p M$ be the linear parallel transport around $\gamma$. The induced connection on $\Lambda^n TM$ in the trivialization by the inverse metric volume element has connection 1-form $-W$. Consequently, its parallel transport yields
\begin{equation}\label{eq:period}
 h_\gamma:=\ln\det\Hol_\gamma=\oint_\gamma W=-\oint_\gamma Q .
\end{equation}
The determinant is positive because the manifold is oriented. We conclude that the de Rham class $[W]\in H^1_{\rm dR}(M)$ represents the logarithm of the determinant character of the flat connection. More explicitly,
\begin{equation}\label{eq:exact}
 [W]=0\quad\Longleftrightarrow\quad\det\Hol_\gamma=1\quad\text{for every closed curve }\gamma.
\end{equation}
The equivalence between the existence of a parallel volume form and the triviality of the determinant character is a standard fact in affine geometry \cite{goldmanhirsch,goldman2022}. Of course, the vanishing of $[W]$ does not imply that the full linear holonomy or the affine monodromy is trivial. When $W=d\sigma$, the positive $n$-form $\nu=e^{-\sigma}\mu$ satisfies $\nabla\nu=0$ by virtue of \eqref{eq:trace}. Its constant normalization is not fixed by the connection. We shall use this volume form while discussing the variational problem.

\section{Lagrange formulation of the theory}\label{sec:variation}
In the Lagrangian formalism we start with an action $S=\int_M L$, where $L$ is an $n$-form. We consider the class of theories in which the independent flat connection occurs in the bulk Lagrangian only through $W$ and a finite number of its Levi-Civita derivatives, apart from the GR-equivalent term. Since the latter differs from the Riemannian Einstein-Hilbert Lagrangian by an exact form, we work with the Riemannian representative after specifying the corresponding boundary completion \cite{coincident,general}. We assume that the matter Lagrangian does not depend on the independent affine connection. In particular no connection-dependent boundary functional beyond the specified completion is included in the free-boundary calculations below.

\subsection{Form of Lagrangian}
In order to illustrate our general arguments explicitly, we consider the following Lagrangian $n$-form:
\begin{equation}\label{eq:action}
 L=\frac{1}{2\kappa}\left(\widetilde R^{ab}\wedge\mathord{\ast}e_{ab}+2P(X)\mathord{\ast}1\right)+L_m,
 \qquad X\mathord{\ast}1=-\tfrac12 Q\wedge\mathord{\ast}Q .
\end{equation}
Equivalently, $X=-W_\mu W^\mu/2$. Here $\kappa>0$ is the gravitational coupling, $P$ is a sufficiently smooth function of $X$, $\widetilde R^a{}_b$ is the Riemannian curvature 2-form and $L_m$ is the matter Lagrangian. In the particular case $P(X)=\gamma X$, the additional non-metricity term is $-\gamma Q\wedge\mathord{\ast}Q/(2\kappa)$. In coordinate notation \eqref{eq:action} reads $S=(2\kappa)^{-1}\int_M[\Ric+2P(X)]\mu+S_m$. The exterior-form notation is useful also for more general trace Lagrangians: after integrations by parts at fixed metric we write the variation in terms of an $(n-1)$-form $J$,
\begin{equation}\label{eq:current}
 \delta_W S=-\frac1\kappa\int_M\delta W\wedge J,
 \qquad dJ=\E\mathord{\ast}1.
\end{equation}
For \eqref{eq:action}, $\delta X\mathord{\ast}1=-\delta W\wedge\mathord{\ast}W$ at fixed $g$, and therefore
\begin{equation}\label{eq:currentPX}
 J=P_X\mathord{\ast}W=-P_X\mathord{\ast}Q,\qquad \E=\F:=\LC_\mu(P_XW^\mu),\qquad P_X=\frac{dP}{dX}.
\end{equation}
The subsequent connection equations are derived for general $J$ in \eqref{eq:current}; we specialize to \eqref{eq:action} when deriving the metric equations and searching for solutions. All integrations by parts in the bulk use compactly supported variations. Boundary contributions must be retained separately when the boundary data are allowed to vary.

\subsection{Variational connection equations in symmetric teleparallel geometry}
In order to preserve both the curvature-free and torsion-free constraints, we first vary the connection within its orbit under the pullback by diffeomorphisms generated by a globally defined, compactly supported vector field $\zeta$. With the metric held fixed, the infinitesimal connection change is
\begin{equation}\label{eq:stvar}
 \delta\Gamma^\rho{}_{\mu\nu}=\nabla_\mu\nabla_\nu\zeta^\rho.
\end{equation}
This is the Lie derivative of a torsion-free connection with vanishing curvature. Since we keep the metric and the chosen coframe fixed in this variation, the equivalent expression in the orthonormal frame is
\begin{equation}\label{eq:stvarform}
 \delta\omega^a{}_b=D(\iota_bD\zeta^a),\qquad \zeta^a:=e^a(\zeta).
\end{equation}
In fact, $\delta R^a{}_b=D\delta\omega^a{}_b=0$ because $R^a{}_b=0$, and $\delta T^a=\delta\omega^a{}_b\wedge e^b=0$ because the coordinate expression is symmetric in its two lower indices. Both constraints are preserved also by the finite pullback. Taking the trace of \eqref{eq:stvarform} gives $\delta Q=d(\iota_aD\zeta^a)$. Since $W=-Q$, we arrive at
\begin{equation}\label{eq:fvar}
 \delta W=\dd f,\qquad f=-\nabla_\rho\zeta^\rho.
\end{equation}
This is an affine-coordinate orbit variation, not a simultaneous diffeomorphism of the metric and connection. Since the connection is torsion free,
\begin{equation}\label{eq:div}
 \nabla_\rho\zeta^\rho=\LC_\rho\zeta^\rho-W_\rho\zeta^\rho.
\end{equation}
Substituting the variation of $W$ into the action and making use of the exterior derivative rule, we get
\begin{align}
 \delta_\Gamma S&=-\frac1\kappa\int_M df\wedge J
 =-\frac1\kappa\int_M[d(fJ)-f\,dJ]\nonumber\\
 &=\frac1\kappa\int_M f\E\mathord{\ast}1.
\end{align}
Since the first term on the right-hand side of the first line is an exact form with compact support, it does not contribute to the variation. Next, by using \eqref{eq:div} and integrating the Riemannian divergence by parts, we arrive at
\begin{equation}\label{eq:st}
 \delta S=\frac1\kappa\int_M \zeta^\mu(\partial_\mu\E+W_\mu\E)\mu,
 \qquad \dd\E+W\E=0.
\end{equation}
These equations follow already from compactly supported orbit variations. They need not be sufficient for stationarity under all possible flat torsion-free connection deformations.

\subsection{Variational connection equations in general teleparallel geometry}
The GT constraint permits variations $\delta\omega=D_\omega\chi$ with $\chi$ a compactly supported endomorphism of $TM$ \cite{hohmann}. In particular, $\chi=(\eta/n)I$ gives the exact finite deformation $\omega_\epsilon=\omega+(\epsilon/n)\dd\eta\,I$. Its curvature remains zero because the identity commutes with every endomorphism and $\dd^2\eta=0$. This variation changes torsion in general. Its trace implies $\delta W=-\dd\eta$ for arbitrary compactly supported $\eta$. Hence
\begin{equation}\label{eq:gt}
 \E=0\quad\text{(GT)}.
\end{equation}
For this variation the additional torsion is $\delta T^a=(1/n)\dd\eta\wedge e^a$. More explicitly, $\delta_\Gamma S=\kappa^{-1}\int_M \dd\eta\wedge J=-\kappa^{-1}\int_M\eta\E\mu$, which gives \eqref{eq:gt} without using any metric equation. By comparing \eqref{eq:st} and \eqref{eq:gt}, we notice that the same Lagrangian gives different connection equations when torsion is released from the zero constraint. In the GT case any compactly supported exact change of $W$ is realized by a central connection shift, independently of determinant holonomy.

\subsection{Variational metric field equations}\label{sec:metricvariation}
For the Lagrangian \eqref{eq:action}, the metric equation can be derived before making any cosmological ansatz. In the orthonormal frame one varies the coframe rather than the constant components $\eta_{ab}$. In the following calculation, however, we temporarily pass to the coordinate frame and vary $g^{\mu\nu}$ while keeping the independent coordinate connection fixed. This distinction is necessary because the orthonormal connection components themselves depend on the choice of coframe through \eqref{eq:frames}. From \eqref{eq:trace} we have
\begin{subequations}\label{eq:metricvar}
\begin{align}
 \delta\mu&=-\tfrac12g_{\mu\nu}\delta g^{\mu\nu}\mu,\\
 \delta W&=-\tfrac12d(g_{\mu\nu}\delta g^{\mu\nu}),\\
 \delta X&=-\tfrac12 W_\mu W_\nu\delta g^{\mu\nu}-W^\mu\delta W_\mu.
\end{align}
\end{subequations}
Substituting these identities into the non-metricity part of the variation yields, modulo an exact form,
\begin{align}
 \delta[P(X)\mu]&=-\tfrac12\left(P_XW_\mu W_\nu+Pg_{\mu\nu}\right)\delta g^{\mu\nu}\mu
        +\tfrac12d(g_{\mu\nu}\delta g^{\mu\nu})\wedge J\nonumber\\
 &\equiv-\tfrac12\left[P_XW_\mu W_\nu+(P+\F)g_{\mu\nu}\right]\delta g^{\mu\nu}\mu.
\end{align}
In the second line we have used $dJ=\F\mu$. Adding the Riemannian Einstein-Hilbert and matter variations, we obtain
\begin{equation}\label{eq:metric}
 \Ein_{\mu\nu}=\kappa T_{\mu\nu}+P_XW_\mu W_\nu+(P+\F)g_{\mu\nu}.
\end{equation}
Here $T_{\mu\nu}$ is the matter energy-momentum tensor, not the torsion. Passing back to the orthonormal frame, we write the same field equation as an $(n-1)$-form equation:
\begin{equation}\label{eq:metricform}
 \widetilde{\mathcal G}_a=\kappa\tau_a+P_X(\iota_a Q)\mathord{\ast}Q+(P+\F)\mathord{\ast}e_a,
\end{equation}
where $\widetilde{\mathcal G}_a:=\Ein_{ab}\mathord{\ast}e^b$, $\tau_a:=T_{ab}\mathord{\ast}e^b$ and $e_a:=\eta_{ab}e^b$. In the last expression the two minus signs from $W=-Q$ cancel. We can check this result directly in the exterior algebra. Write $\delta e^a=U^a{}_b e^b$ and $u=U^a{}_a$, keeping the coordinate connection fixed. Equation \eqref{eq:frames} gives
\begin{align}
 \delta\omega^a{}_b&=U^a{}_c\omega^c{}_b-\omega^a{}_c U^c{}_b-\dd U^a{}_b,\\
 \delta\mu&=u\mu,\qquad \delta W=\dd u.
\end{align}
Since $\delta g^{\mu\nu}=-2U^{(ab)}X_a^\mu X_b^\nu$, the variation of the kinetic part becomes
\begin{align}
 \delta(P\mu)&=\left(P_X U^a{}_b W_a W^b+Pu\right)\mu-\dd u\wedge J\nonumber\\
 &\equiv \delta e^a\wedge\left[P_X(\iota_a W)\mathord{\ast}W+(P+\F)\mathord{\ast}e_a\right],
\end{align}
where $W_a=\iota_a W$, and we used $e^b\wedge\mathord{\ast}W=W^b\mu$ and $-\dd u\wedge J\equiv u\dd J$. The Einstein--Hilbert variation in these conventions is $-\kappa^{-1}\int_M\delta e^a\wedge\widetilde{\mathcal G}_a$ modulo a boundary term. The matter variation is $\int_M\delta e^a\wedge\tau_a$. Hence the coframe variation with the induced change of the orthonormal connection gives \eqref{eq:metricform} as well. This calculation does not vary the orthonormal connection independently of the coframe when imposing fixed coordinate connection. To determine $\F$, one must impose the connection equation appropriate to ST or GT geometry. We discuss its global consequences next.

\section{Global variational structure of teleparallel gravity}\label{sec:selection}
\subsection{Determinant holonomy and the integration constant}
\result{Determinant-holonomy selection}{thm:selection}
Suppose that a smooth ST configuration on a connected oriented manifold is stationary under \eqref{eq:stvar}, and that the connection-dependent bulk variation is of the form \eqref{eq:current}. If $[W]\ne0$, then $\E\equiv0$. If $[W]=0$, the equation for $\E$ has the general solution $\E=\cC e^{-\sigma}$, where $W=\dd\sigma$ and $\cC$ is constant. The latter expression is a necessary connection equation, not a guarantee of a full solution with $\cC\ne0$.
\finishresult
Equation \eqref{eq:st} is a parallel-section equation for a real flat line with covariant derivative $\dd+W$. A solution which vanishes at a point vanishes along every path from that point. Otherwise it is nowhere zero, and \eqref{eq:st} gives $W=-\dd\ln|\E|$, so that $[W]=0$. In the exact case, $\dd(e^\sigma\E)=0$ gives the stated result. Conversely, nonexactness excludes a nonvanishing parallel section.
\par\smallskip
\medskip\noindent\textit{Relation to the affine-coordinate integration constant.}\ 
In an oriented affine chart $\xi_i$, write $\nu_i=\dd\xi_i^1\wedge\cdots\wedge\dd\xi_i^n=e^{-\sigma_i}\mu$. On an overlap with affine transition $\xi_j=A_{ji}\xi_i+a_{ji}$, put $d_{ji}=\det A_{ji}>0$. Then $\nu_j=d_{ji}\nu_i$ and $\sigma_j=\sigma_i-\ln d_{ji}$. The local equation has the solution $\E=\cC_i e^{-\sigma_i}$, so equality of the global scalar $\E$ requires
\begin{equation}\label{eq:glueconstant}
 \cC_j=d_{ji}^{-1}\cC_i.
\end{equation}
This is the chart-transition law for the integration constant appearing in the affine-coordinate derivation of \cite{bello}. It is a parallel section of a flat line (expressed in local parallel frames), rather than a freely specifiable common real number on arbitrary affine atlases. Transport around a loop with nonunit determinant forces that section to vanish. This supplies the global descent condition missing if one simply treats the local affine-coordinate formula as a global scalar description. The conclusion is specific to the real determinant character; the full affine holonomy may remain nontrivial even when this character is trivial.

It is worthy to note that the normalization change $\sigma\mapsto\sigma+c$ is accompanied by $\cC\mapsto e^c\cC$. Thus the zero/nonzero distinction is invariant. Since $\dd W=0$, its periods are invariant under homology of the spatial cycles. On $I\times\Sigma$ the determinant character is constant in time, provided the connection remains smooth and flat and the topology fixed. The result is independent of the choice of $P$, and applies to higher-derivative trace functionals whenever \eqref{eq:current} holds. It does not apply to arbitrary teleparallel actions with independent trace-free non-metricity, torsion or direct connection-matter couplings.

\result{Flux and the integration constant}{cor:flux}
In the exact sector, on any compact oriented region $U\subset M$ with smooth boundary,
\begin{equation}\label{eq:flux}
 \cC\int_U e^{-\sigma}\mu=\int_{\partial U}J.
\end{equation}
In particular, on a closed compact space-time the integration constant vanishes. It also vanishes on a compact slab if the net boundary flux of $J$ is zero.
\finishresult
This follows directly from $\dd J=\E\mu=\cC e^{-\sigma}\mu$ and Stokes' theorem. The integral of the positive volume form on a nonempty compact region is strictly positive.
\par\smallskip
Notice that on a slab the boundary orientations give the difference of the fluxes through the final and initial slices. This condition is independent of whether the connection variations are allowed to change the normalized affine volume. Thus trivial determinant holonomy is necessary, but not sufficient, for a nonzero constant: a globally compatible current and appropriate boundary data are also required. No vanishing flux at temporal infinity is assumed on a noncompact space-time.

\subsection{Scalar variations and twisted cohomology}\label{sec:cohom}
In the previous subsection we examined the connection equation without determining explicitly all scalar variations that can be generated by the vector field. Now we investigate the converse problem. Given a compactly supported scalar $f$, under what conditions can we find a compactly supported $\zeta$ such that \eqref{eq:fvar} is satisfied? To this end we introduce the following differential operator:
\begin{equation}\label{eq:twisted}
 D_W=\dd-W\wedge,\qquad D_W^2=0.
\end{equation}
The differential acts on ordinary forms in the global metric-volume trivialization; equivalently, it is the flat de Rham differential with coefficients in a rank-one local system. For $\alpha=\iota_\zeta\mu$, equations \eqref{eq:fvar}--\eqref{eq:div} imply
\begin{equation}\label{eq:divform}
 f\mu=-D_W\alpha.
\end{equation}
Here $\zeta\mapsto\iota_\zeta\mu$ is an isomorphism from compactly supported vector fields to compactly supported $(n-1)$-forms. We use compact support in $M^\circ$, or in $M$ if there is no boundary.

\result{Image of the scalar variations}{thm:image}
For a flat torsion-free connection on a connected oriented manifold, the image of $-\operatorname{div}_\Gamma$ acting on smooth compactly supported vector fields is
\begin{equation}\label{eq:image}
 \begin{cases}
 \{f\in C_c^\infty(M^\circ):\ \int_M f\nu=0\},& W=\dd\sigma,\ \nu=e^{-\sigma}\mu,\\[2pt]
 C_c^\infty(M^\circ),&[W]\ne0.
 \end{cases}
\end{equation}
Consequently the image has algebraic codimension one or zero, respectively, in the indicated function space.
\finishresult
For $W=\dd\sigma$, multiplication by $e^{-\sigma}$ identifies $D_W$ with the ordinary exterior differential: $e^{-\sigma}D_W\alpha=\dd(e^{-\sigma}\alpha)$. By compactly supported top-degree de Rham cohomology on a connected oriented manifold, a compactly supported top form is exact with compact support if and only if its integral vanishes \cite{bott,hatcher}. Applying this to \eqref{eq:divform} proves the first case. In the second case, compact-support Poincar\'e duality with local coefficients identifies the dual of $H^n_{c,D_W}(M^\circ)$ with the space of parallel sections of the dual flat line (equivalently one may use top-degree compact-support cohomology and degree-zero homology with local coefficients). The dual line has differential $\dd+W$. It has no nonzero parallel section by the same path argument as in Result~\ref{thm:selection}. Therefore $H^n_{c,D_W}(M^\circ)=0$, and every compactly supported top form is $D_W$-exact with compact support. Equation \eqref{eq:divform} and the contraction isomorphism complete the proof. The inclusion of the interior into a smooth manifold with boundary is a homotopy equivalence, so its determinant character is unchanged.
\par\smallskip

\par It is worthwhile to emphasize the following point. 
The codimension refers to the image of the divergence in the scalar test-function space, not to the dimension of the complete connection moduli space or the number of local propagating modes. The map $f\mapsto\dd f$ has a constant kernel on a closed compact manifold. In that case, any primitive can be shifted by a constant to satisfy the weighted-zero-integral condition, so the projected space of exact one-form variations is the same in both determinant sectors. This is consistent with Result~\ref{cor:flux}. On a connected noncompact interior, including the finite slab with boundary collars used below, compact support excludes nonzero constants. There the codimension jump is also a jump in the space of compactly supported primitive variations, identified injectively with their exact one-forms.
\par

\subsubsection{The limit of trivial determinant holonomy}
Let us examine how the variation field behaves when the determinant character approaches the trivial one. Fix a metric, a closed exact form $W_0=\dd\sigma_0$, and a smooth closed one-form $w$. Consider a family $W_\epsilon=W_0+\epsilon w$ with $[w]\ne0$. On a compact slab let $f\in C_c^\infty(M^\circ)$ be fixed and suppose that $\int_M f\nu_0\ne0$, where $\nu_0=e^{-\sigma_0}\mu$. For each $\epsilon\ne0$ Result~\ref{thm:image} provides a compactly supported generator $\zeta_\epsilon$ (provided the trace is realized by a flat torsion-free connection) with
\begin{equation}
 f=-\LC_\mu\zeta_\epsilon^\mu+W_{\epsilon\mu}\zeta_\epsilon^\mu.
\end{equation}
Integrating against $\nu_0$ and using the divergence theorem with respect to that volume gives
\begin{equation}\label{eq:singulargen}
 \int_M f\nu_0=\epsilon\int_M w(\zeta_\epsilon)\nu_0.
\end{equation}
Choose an auxiliary positive-definite metric $k$ on the slab, used only to define norms. Then
\begin{equation}
 \|\zeta_\epsilon\|_{L^1(k,\nu_0)}\ge
 \frac{|\int_M f\nu_0|}{|\epsilon|\,\|w\|_{L^\infty(k)}}.
\end{equation}
The numerator is nonzero by assumption. No family of generators for this fixed primitive can remain bounded as $\epsilon\to0$. This is a statement about the inverse of a projected variation map, not a claim of a physical strong-coupling scale. The estimate requires a fixed reference normalization and the compact-support conditions stated above. It explains why the freedom gained at nonzero determinant character cannot be extended continuously to the missing primitive direction at zero character.

In the exact case the annihilator of the image in \eqref{eq:image}, with respect to the pairing $\int f\E\mu$, is the one-dimensional space spanned by $e^{-\sigma}$. In the nonexact case the annihilator is zero. This reproduces Result~\ref{thm:selection} and shows that the integration constant is the dual variable of a missing scalar variation. For a compact oriented spatial slice $\Sigma$ with $b_1(\Sigma)=0$, all determinant characters on $I\times\Sigma$ are trivial; for $b_1>0$ nontrivial characters may exist, subject to the existence of an appropriate flat connection. Section~\ref{sec:realize} provides explicit realizations for flat slices.

\subsection{Finite connection deformations}\label{sec:finite}
Up to this point the arguments concern infinitesimal variations. We would now like to extend them to finite deformations while preserving the initial affine structure up to pullback. For this purpose it is important to keep track of the normalization of the parallel volume form and of the support of the deformation.
\result{Finite trace deformation in an affine orbit}{thm:finite}
Let $M$ and $\Gamma_0$ satisfy the hypotheses of Result~\ref{thm:image}, let $W_0$ be the initial trace, and let $f\in C_c^\infty(M^\circ)$. If $[W_0]\ne0$, there is a compactly supported isotopy with endpoint $\Psi$ such that $\Gamma_1=\Psi^*\Gamma_0$ has $W_1=W_0+\dd f$ at fixed $g$. If $W_0=\dd\sigma_0$, the same conclusion follows provided
\begin{equation}\label{eq:finitecondition}
 \int_M(e^{-f}-1)\nu_0=0,\qquad \nu_0=e^{-\sigma_0}\mu.
\end{equation}
The condition is also necessary for the normalized finite volume-form deformation $\Psi^*\nu_0=e^{-f}\nu_0$. It is necessary for the trace deformation itself when a common normalization on an unchanged collar or end is imposed. The full affine holonomy representation is preserved up to affine conjugacy.
\finishresult
For the construction, on the universal cover $\pi:\widetilde M\to M$ write $\pi^*W_0=\dd\widetilde\sigma_0$ and $\widetilde\nu_0=e^{-\widetilde\sigma_0}\pi^*\mu$. For a deck transformation $\gamma$ the volume form obeys $\gamma^*\widetilde\nu_0=e^{-h_\gamma}\widetilde\nu_0$. The desired form $\widetilde\nu_1=e^{-\pi^*f}\widetilde\nu_0$ has the same equivariance character. Define the positive top forms $\mu_s=(1-s+se^{-f})\mu$ on $M$. By Result~\ref{thm:image} (or its top-form proof), the equation
\begin{equation}
 D_{W_0}\alpha=(e^{-f}-1)\mu
\end{equation}
has a compactly supported solution $\alpha$ whenever $[W_0]\ne0$, and in the exact case precisely under \eqref{eq:finitecondition}. Set $\iota_{X_s}\mu_s=-\alpha$. Since $\mu_s$ is positive for $s\in[0,1]$, $X_s$ is smooth with support in a common compact set. Its flow $\Phi_s$ exists on the full interval, fixes a neighborhood of the boundary, and admits an identity-starting deck-equivariant lift. Let $\widetilde\nu_s=e^{-\widetilde\sigma_0}\pi^*\mu_s$. Cartan's formula for top forms gives
\begin{align}
 \frac{\dd}{\dd s}(\widetilde\Phi_s^*\widetilde\nu_s)
 &=\widetilde\Phi_s^*(\partial_s\widetilde\nu_s+\dd\iota_{\widetilde X_s}\widetilde\nu_s)\\
 &=\widetilde\Phi_s^*\big[e^{-\widetilde\sigma_0}\pi^*((e^{-f}-1)\mu-D_{W_0}\alpha)\big]=0.
\end{align}
Thus $\widetilde\Phi_1^*\widetilde\nu_1=\widetilde\nu_0$. Taking $\Psi=\Phi_1^{-1}$, the pullback connection $\Gamma_1$ preserves $\widetilde\Psi^*\widetilde\nu_0=\widetilde\nu_1$. Equation \eqref{eq:trace} gives $W_1=W_0+\dd f$. Curvature and torsion are preserved by pullback. If a developing map for $\Gamma_0$ is $\mathrm{dev}_0$, then $\mathrm{dev}_0\circ\widetilde\Psi$ is a developing map for $\Gamma_1$ with the same marked affine monodromy, because the lift commutes with deck transformations. Changing the affine frame conjugates the representation. Finally in the exact case the normalized volume identity implies \eqref{eq:finitecondition} by change of variables; for noncompact manifolds this holds for the integrable compactly supported difference. If both normalized parallel forms agree on a fixed collar or end, their constant relative normalization is fixed there, so necessity also applies to the trace deformation.
\par\smallskip
The construction above adapts the classical volume-form method of Moser \cite{moser} using a twisted differential. It establishes the projected orbit of the trace, not a classification of all affine structures with the same holonomy. In particular, no assertion of affine geodesic completeness is made. On a closed compact manifold in the exact sector, adding a constant to $f$ does not change $\dd f$ and can be used to meet \eqref{eq:finitecondition}; the integral condition is for the normalized volume, not an unnormalized one-form.

\subsubsection{An explicit finite deformation}
For $M=I\times\T^3$ with $x\sim x+L_x$, take the metric volume $\mu=V(t)\dd t\wedge\dd x\wedge\dd y\wedge\dd z$, and set $\Gamma^0{}_{00}=\dot V/V$, $\Gamma^1{}_{11}=b\ne0$, with other components zero. This defines a flat torsion-free connection with $W_0=-b\dd x$. Its lifted parallel volume form is $\widetilde\nu_0=e^{bx}\pi^*\mu$. For any $f\in C_c^\infty(I)$ the globally defined map
\begin{equation}
 \Psi_f(t,x,y,z)=(t,x-f(t)/b,y,z)
\end{equation}
is isotopic to the identity and fixes the boundary collar. Since its Jacobian is one, $\Psi_f^*\widetilde\nu_0=e^{-f}\widetilde\nu_0$. It therefore realizes $W_1=-b\dd x+\dot f\dd t$. No weighted-integral constraint is needed. The factor $1/b$ illustrates the discontinuity of this particular orbit construction at $b=0$; it does not prove a physical strong-coupling singularity.

\subsection{Affine volume and variational boundary data}\label{sec:volume}
Consider a compact slab $M=[t_1,t_2]\times\Sigma$, with $\Sigma$ closed and oriented. In the exact sector let the normalization of $\nu=e^{-\sigma}\mu$ be fixed on a reference collar, and define
\begin{equation}
 \va=\int_M\nu.
\end{equation}
At fixed $g$, a scalar change $\delta\sigma=f$ induces $\delta\va=-\int_M f\nu$. Thus the variations in Result~\ref{thm:image} are exactly the tangent directions of the fixed-volume condition for compactly supported scalar variations. At a solution of the orbit equation, equation \eqref{eq:current} gives
\begin{equation}\label{eq:work}
 \delta_\Gamma S=\frac{\cC}{\kappa}\int_M f\nu
 =-\frac{\cC}{\kappa}\delta\va.
\end{equation}
The first equality applies to exact changes of $W$ with interior compact support in the normalized primitive; it uses the specified bulk representative. The relation is invariant under a fixed rescaling of the parallel volume, accompanied by the inverse rescaling of $\cC$. It is not meaningful to vary the arbitrary normalization itself as if it were a connection variable.

\subsubsection{Scalar description at fixed affine volume}
For \eqref{eq:action} in the exact sector set $W=\dd\sigma$ and regard $\sigma$ and $g$ as independent. For a prescribed normalized affine volume $\va^*$ the constrained scalar action is
\begin{equation}\label{eq:reduced}
 S_{\mathrm{red}}=\frac1{2\kappa}\int_M[\Ric+2P(X)]\mu+S_m
 +\frac{\cC}{\kappa}\left(\int_M e^{-\sigma}\mu-\va^*\right).
\end{equation}
By varying $\sigma$ we get $\F=\cC e^{-\sigma}$. Variation of $g$ at fixed $\sigma$ gives the metric field equation \eqref{eq:metric}, since the volume constraint contributes the term $\cC e^{-\sigma}g_{\mu\nu}$. Accordingly, the reduced scalar description reproduces the field equations previously obtained by varying the independent metric and connection. The reduced scalar multiplier is not a new propagating field. On a given connection orbit the normalized volume constraint and finite realization in Result~\ref{thm:finite} identify its geometric meaning. This is a projected equivalence of variational problems, not a bijection of all connection fields with scalar fields. The analogy with the global volume variable of unimodular gravity \cite{henneaux} is useful, but the volume here is the normalized affine volume, not the metric four-volume, and the integration constant couples through $e^{-\sigma}$. Equation \eqref{eq:work} is a first-variation relation and by itself does not establish a canonical pair in a Hamiltonian reduction.

\subsubsection{Consistency with the metric Bianchi identity}
For the first-derivative model it is important to distinguish the connection equation from an independent local propagating equation. For a closed $W$,
\begin{align}
 \LC^\mu(P_XW_\mu W_\nu+Pg_{\mu\nu})
 &=\F W_\nu+P_X W^\mu\LC_\mu W_\nu+P_X\partial_\nu X\\
 &=\F W_\nu.
\end{align}
Here $W^\mu\LC_\mu W_\nu=-\partial_\nu X$ follows from $\dd W=0$. Taking the divergence of the metric equation \eqref{eq:metric} therefore gives $\partial_\nu\F+W_\nu\F=0$ whenever the matter stress tensor is Levi-Civita conserved. In this setting the ST bulk connection equation is already a consequence of the metric equations and matter conservation. The GT condition $\F=0$ is stronger in the exact sector. This check is useful for interpreting the global selection rule: its significance is not an extra independent local field equation but the global integrability of the scalar expression and the choice of admissible variations.

In a nonexact sector the metric equation reduces to that of a closed one-form with Lagrangian $P(X)$ and $\F=0$. If the class is held fixed, write $W=W_{\mathrm{ref}}+\dd\sigma$ using a fixed closed representative. Varying the scalar gives $\F=0$; varying the metric at fixed $W_{\mathrm{ref}}$ and $\sigma$ gives $\Ein_{\mu\nu}=\kappa T_{\mu\nu}+P_XW_\mu W_\nu+Pg_{\mu\nu}$. These are precisely the projected ST equations in that sector, and the GT equations in any fixed class. The realization theorem below supplies a converse on the stated compact flat spatial topologies. The scalar description is not a classification of the trace-free connection and does not identify all global gauge degrees of freedom.

\subsubsection{Boundary conditions for connection and affine coordinates}
For a direct example let the volume density be $V(t)$ in periodic coordinates on a torus, and take
\begin{equation}\label{eq:gamma0}
 \Gamma^0{}_{00}=\frac{\dot V}{V}-\dot\sigma,\qquad \Gamma^\rho{}_{\mu\nu}=0\quad\text{otherwise}.
\end{equation}
This connection is flat and torsion free and $W=\dot\sigma\,\dd t$. Its normalized developing time is $\xi^0(t)=\int_{t_1}^t V(u)e^{-\sigma(u)}\dd u$. For $f\in C_c^\infty((t_1,t_2))$ change $\sigma$ to $\sigma+\epsilon f$, keeping $g$ fixed, so that only $\Gamma^0{}_{00}$ changes by $-\epsilon\dot f$. This is an exact family of flat torsion-free connections unchanged on both boundary collars, with unchanged spatial affine monodromy. However,
\begin{equation}
 \delta[\xi^0(t_2)-\xi^0(t_1)]=-\int_{t_1}^{t_2}V e^{-\sigma}f\,\dd t,
\end{equation}
which need not vanish. Hence fixing the connection on the boundary collars does not force the developing-map endpoints (or the affine volume) to be fixed. If all of these deformations are admitted, \eqref{eq:work} implies $\cC=0$ for this family. More generally, a single admitted normalized exact deformation of nonzero $\delta\va$ suffices to remove $\cC$. This conclusion does not require releasing spatial holonomy. It does require the stated boundary functional and the existence of such a deformation; we do not assert that every affine manifold admits it under arbitrary boundary data.

\subsubsection{Variations of determinant holonomy}
On a torus write $W=\dd\sigma+\sum_i h_i\eta^i$ with $\eta^i=\dd x^i/L_i$. At fixed metric, for the first-derivative model \eqref{eq:action}, a finite connection family realizing independent changes in $h_i$ at fixed $\sigma$ gives the necessary conditions
\begin{equation}\label{eq:freeh}
 \int_M P_X\eta^i\wedge\mathord{\ast} W=0
\end{equation}
if stationarity is required under these variations and no connection-dependent boundary terms are added. Such families are explicitly constructed in Section~\ref{sec:realize}. In general a holonomy change is not generated by a globally defined compactly supported $\zeta$, and cannot vanish on an entire temporal collar containing the spatial cycles. For a homogeneous diagonal Bianchi-I metric and $W=-b\dd x$, variation of $b$ gives
\begin{equation}\label{eq:freeb}
 \frac{\partial S}{\partial b}=-\frac{V_0b}{\kappa}\int_{t_1}^{t_2}\frac{V}{A^2}P_X\,\dd t,
\end{equation}
where $A$ is the scale factor along $x$, $V$ is the product of the scale factors, and $V_0$ is the coordinate spatial volume. If $P_X>0$, $A,V>0$ and the time slab is regular, free variation of $b$ forces $b=0$. In contrast the fixed-sector solutions below need only satisfy the interior equations. Equation \eqref{eq:freeb} is not a universal prohibition of determinant holonomy in all variational ensembles.

\begin{table}[ht]
\centering\small
\caption{Scalar Euler expressions under the specified variations. The last column concerns only the trace-dependent action class.}\label{tab:ensemble}
\begin{tabular}{@{}lll@{}}\toprule
Geometry & Variations and sector & Allowed $\E$ \\\midrule
ST & Orbit, exact $W=\dd\sigma$ & $\cC e^{-\sigma}$ \\
ST & Orbit, nonexact $W$ & $0$ \\
ST & Exact sector, volume-changing variation admitted & $0$ \\
GT & Arbitrary compactly supported trace shift & $0$ \\\bottomrule\end{tabular}
\end{table}

\section{Global teleparallel connections on compact flat cosmological slices}\label{sec:realize}
\result{Global realization on a torus}{thm:realize}
On $I\times\T^3$, every smooth Lorentz metric and every smooth closed one-form $W$ can be realized as \eqref{eq:W} for a globally defined flat torsion-free connection.
\finishresult
To construct the connection, we use periodic spatial coordinates $x^i\sim x^i+L_i$ and decompose $W=\dd\sigma-\sum_i b_i\dd x^i$, with $\sigma$ globally smooth and $b_i$ constant. On the universal cover define
\begin{align}
 \xi^i&=\begin{cases}(e^{b_ix^i}-1)/b_i,&b_i\ne0,\\x^i,&b_i=0,\end{cases}\\
 \xi^0(t,\mathbf x)&=\int_{t_*}^t\sqrt{|g(u,\mathbf x)|}e^{-\sigma(u,\mathbf x)}\,\dd u.
\end{align}
The Jacobian $J^\alpha{}_{\mu}=\partial_\mu\xi^\alpha$ is block triangular, with positive determinant
\begin{equation}
 \mathcal J=\sqrt{|g|}e^{-\sigma}e^{\sum_i b_ix^i}.
\end{equation}
 Hence $\xi$ is a local diffeomorphism everywhere. Pulling back the standard affine connection gives $\Gamma^\rho{}_{\mu\nu}=(J^{-1})^\rho{}_\alpha\partial_\mu\partial_\nu\xi^\alpha$, flat and torsion free, and its trace is $\dd\ln\mathcal J$. Equation \eqref{eq:trace} gives exactly the prescribed $W$. The time coordinate is periodic in $\mathbf x$; under each lattice generator $\xi^i\mapsto e^{b_i L_i}\xi^i+(e^{b_iL_i}-1)/b_i$ (with the continuous limit at $b_i=0$), other spatial coordinates unchanged. These constant affine transformations ensure descent of the connection. No completeness of the developing image is required.
\par\smallskip

We notice that this construction depends smoothly on $b_i$, including at zero. The determinant character is $h_i=-b_iL_i$. It establishes existence, not uniqueness, and does not identify trace-free connection variables with additional propagating degrees of freedom.

\subsection{Other orientable compact flat spaces}
Let $\Sigma=\R^3/\mathcal B$, where $\mathcal B$ is a Bieberbach group and its point group is $F$. The six orientable compact flat three-manifold types are listed in Table~\ref{tab:flat} \cite{platycosms}. The finite translation cover and averaging over $F$ identify $H^1(\Sigma;\R)$ with the invariant spatial covectors. For the four cyclic screw types the invariant covectors are multiples of $\dd z$ along the common rotation axis. For any closed trace form write $W=\dd\sigma-b\dd z$ and choose $\xi^z=(e^{bz}-1)/b$, $\xi^x=x$, $\xi^y=y$; the time coordinate is defined as in the torus construction. Each deck map acts by an affine transformation on $(\xi^x,\xi^y)$ and by a constant affine transformation on $\xi^z$, because the rotations fix the $z$ axis. The invariant integrand of $\xi^0$ is well defined since the Euclidean deck transformations have determinant one. The induced connection therefore descends. For the Hantzsche--Wendt space no invariant covector exists, so $W$ is necessarily exact and the construction with unchanged spatial affine coordinates suffices. The canonical Euclidean linear holonomy may be nontrivial even in this exact sector.
\begin{table}[ht]
\centering
\caption{Determinant sectors of orientable compact flat spatial manifolds. The number $b_1$ counts realizable independent logarithmic determinant periods, not propagating modes.}\label{tab:flat}
\begin{tabular}{@{}lccc@{}}\toprule
Spatial type & Point group $F$ & $b_1$ & Nonexact trace possible \\\midrule
Torus & $1$ & 3 & Yes \\
Half-turn & $\mathbb Z_2$ & 1 & Yes \\
Third-turn & $\mathbb Z_3$ & 1 & Yes \\
Quarter-turn & $\mathbb Z_4$ & 1 & Yes \\
Sixth-turn & $\mathbb Z_6$ & 1 & Yes \\
Hantzsche--Wendt & $\mathbb Z_2\times\mathbb Z_2$ & 0 & No \\\bottomrule\end{tabular}
\end{table}
In summary, the topology restricts the available determinant sectors; it does not select a nontrivial character by itself. In particular, zero first Betti number does not forbid other forms of affine holonomy.

\subsection{Explicit contracting homotopy on the nonexact flat sectors}\label{sec:contraction}
The top-degree compact-support result in Result~\ref{thm:image} does not generally require or imply the vanishing of twisted cohomology in every degree. On the flat cosmological slices above, however, a stronger statement holds. The vanishing of ordinary twisted cohomology for a nonzero parallel 1-form on a closed Riemannian manifold is known (see Ref.~\cite{moroianu2021} and the references therein). Here we give an explicit contracting operator on the product space-time which also preserves compact support. Let $W=\dd\sigma+\theta$, where $\theta$ is a nonzero, globally defined Euclidean parallel spatial one-form. Such a representative exists for every nonzero class by averaging over the finite point group. Write $Z=\theta^\sharp$ using the auxiliary flat spatial metric, extended without a time component, and put $c=\theta(Z)>0$. The complete flow $\phi_r$ of $Z$ consists of Euclidean isometries on the spatial quotient, fixes time, and preserves $\theta$. Cartan's formula gives
\begin{equation}
 D_\theta\iota_Z+\iota_Z D_\theta=\mathcal L_Z-c.
\end{equation}
For a smooth form $\beta$ define
\begin{equation}
 B\beta=-\int_0^\infty e^{-cr}\phi_r^*\beta\,\dd r.
\end{equation}
The integral and its derivatives converge locally uniformly: the spatial slice is compact and the flow preserves the auxiliary product metric and its connection. It preserves compact support in the time direction. Integration by parts gives $(\mathcal L_Z-c)B\beta=\beta$, and $B$ commutes with $D_\theta$. Since $D_W=e^\sigma D_\theta e^{-\sigma}$, the degree-minus-one operator
\begin{equation}\label{eq:contract}
 \mathsf K_W\beta=e^\sigma\iota_Z B(e^{-\sigma}\beta)
\end{equation}
satisfies the identity
\begin{equation}
 D_W\mathsf K_W+\mathsf K_W D_W=\mathrm{id}.
\end{equation}
Thus both the ordinary and compactly supported twisted de Rham cohomology of $I\times\Sigma$ vanish in every degree for a nontrivial real determinant character on these flat slices (for a slab use compact support in the interior). In particular the primitive needed in the finite deformation theorem is explicitly $\alpha=\mathsf K_W[(e^{-f}-1)\mu]$. This is a constructive alternative to duality for these examples, not a claim of acyclicity for an arbitrary space-time. Its inverse need not be uniform as the character tends to the identity, in agreement with the lower bound in section~\ref{sec:cohom}.

\subsection{Boundary-volume freedom beyond homogeneity}\label{sec:boundarygeneral}
We can now extend the boundary example of section~\ref{sec:volume} beyond FLRW. Take a compact slab over any of the six flat spaces, and the exact-sector realization with $\xi^i=x^i$ on the cover and $\partial_t\xi^0=\sqrt{|g|}e^{-\sigma}>0$. Fix its initial normalization. Let $\chi(t)$ be zero near the initial slice and one near the final slice, with derivative supported in the interior, and define
\begin{equation}
 \xi^0_\epsilon=\xi^0+\epsilon\chi(t),\qquad \xi^i_\epsilon=\xi^i.
\end{equation}
For sufficiently small $|\epsilon|$ the determinant stays positive, because the original determinant is bounded away from zero on the compact slab. Spatial deck transformations still act by the same constant affine maps. On each temporal collar the new developing map differs from the old one by a constant affine translation, so the connection is unchanged there. Let $\mu_\Sigma$ denote the Euclidean spatial volume form of the quotient. The normalized parallel volume changes by
\begin{equation}
 \nu_\epsilon=\nu_0+\epsilon\chi'(t)\dd t\wedge\mu_\Sigma,\qquad
 \va(\epsilon)-\va(0)=\epsilon\int_\Sigma\mu_\Sigma.
\end{equation}
The normalized primitive changes by $-\ln(1+\epsilon\chi'/\partial_t\xi^0)$, supported in the interior. Hence the action derivative at an orbit-stationary configuration is $-\cC\int_\Sigma\mu_\Sigma/\kappa$. If stationarity under these collar-fixed deformations is required, $\cC=0$. No homogeneity assumption on $g$ or $\sigma$ enters this example. The deformation is proved for the specified global realization family, not for every affine structure on the same manifold. It clarifies that fixing the spatial marked monodromy and both connection collars does not in general fix the normalized affine volume.

\section{Some classes of cosmological solutions}\label{sec:cosmo}
From now on, in order to obtain some exact solutions, we first specialize to $P(X)=\gamma X$, $\gamma>0$, on $I\times\T^3$, with $S_m=0$. The metric equations \eqref{eq:metric} become
\begin{equation}\label{eq:canonical}
 \Ein_{\mu\nu}=\gamma\left[W_\mu W_\nu-\tfrac12 g_{\mu\nu}W^2+g_{\mu\nu}\LC_\rho W^\rho\right].
\end{equation}
Here $\F=\gamma\LC_\rho W^\rho$. We investigate the solutions in the two determinant sectors separately. For classifications of homogeneous and isotropic connections in symmetric and general teleparallel cosmology, we refer to Refs.~\cite{hohmanncosmo,heisenbergcosmo}. Local analogues of these solutions in scalar and $p$-form cosmology have been studied in Refs.~\cite{bello,normann,orjuela}. Our aim here is to realize the solutions through globally defined flat connections and to compare their variational boundary conditions.

\subsection{Exact sector with nonzero integration constant}
Let us choose the following orthonormal coframe on the positive-time interval,
\begin{equation}\label{eq:flrwcoframe}
 e^0=dt,\qquad e^1=a(t)dx,\qquad e^2=a(t)dy,\qquad e^3=a(t)dz .
\end{equation}
Thus $g=\eta_{ab}e^a\otimes e^b$ is the spatially flat FLRW metric. Taking the full connection of \eqref{eq:gamma0}, and using $V=a^3$, we have
\begin{equation}\label{eq:flrwomega}
 \omega^0{}_0=(3H-\dot\sigma)e^0,\qquad
 \omega^i{}_j=-H\delta^i_j e^0,\qquad
 \omega^0{}_i=\omega^i{}_0=0,
\end{equation}
where $H:=\dot a/a$. Indeed, $\dd e^0=0$, $\dd e^i=He^{0i}$, and $\omega^i{}_j\wedge e^j=-He^{0i}$, which yield $T^a=0$. The connection is diagonal and each entry is a function of $t$ times $\dd t$; hence both $\dd\omega^a{}_b$ and $\omega^a{}_c\wedge\omega^c{}_b$ vanish. Also $Q=-\dot\sigma e^0$, so that $W=d\sigma$ and all spatial determinant holonomies are trivial. Now the field equations \eqref{eq:canonical} and \eqref{eq:st} take the forms
\begin{subequations}\label{eq:flrwode}
\begin{align}
 3H^2&=\frac{\gamma}{2}\dot\sigma^2-\F,\\
 -2\dot H&=\gamma\dot\sigma^2,\\
 \F&=-\gamma(\ddot\sigma+3H\dot\sigma),\\
 \dot\F+\dot\sigma\F&=0.
\end{align}
\end{subequations}
Let us search for a power-law solution $a=a_0(t/t_0)^p$, $\sigma=\sigma_0+s\ln(t/t_0)$. For $\F\ne0$, the last two equations of \eqref{eq:flrwode} imply $s=2$. Then the second equation gives $p=\gamma s^2/2=2\gamma$. Explicitly, $\F=\gamma s(1-3p)/t^2$, and the first equation becomes $3p^2=\gamma s^2/2-\gamma s(1-3p)$. For $s=2$ and $p=2\gamma$ the right-hand side equals $12\gamma^2$, as required. The last equation becomes $(s-2)\F/t=0$. Consequently,
\begin{equation}\label{eq:flrw}
 a=a_0(t/t_0)^{2\gamma},\qquad \sigma=\sigma_0+2\ln(t/t_0).
\end{equation}
The coordinate connection has $\Gamma^0{}_{00}=(6\gamma-2)/t$ and $\F=\gamma(2-12\gamma)/t^2$. Accordingly, the integration constant is $\cC=\gamma(2-12\gamma)e^{\sigma_0}/t_0^2$. The value $\gamma=1/6$ yields the zero-constant limit, whereas the solution is accelerated for $\gamma>1/2$. The nonzero-constant solution is admitted by the fixed-affine-volume orbit principle with matching boundary data. On the other hand, it is excluded if an affine-volume-changing variation is admitted, as discussed in Section~\ref{sec:volume}, or if the GT connection equation is imposed.

Locally the scalar $\varphi=\sqrt{\gamma/\kappa}\,\sigma$ has the effective potential $U(\varphi)=-(\cC/\kappa)\exp[-\sqrt{\kappa/\gamma}\,\varphi]$. This integration-constant potential mechanism is known \cite{bello}. It is the dependence of its existence on holonomy and the ensemble that concerns us. The solution is included to illustrate the role of the affine boundary data, not as a phenomenologically viable model of inflation. For $\gamma>1/2$ the quantity $-\dot H/H^2=1/(2\gamma)$ is constant and less than unity, so the exact power-law solution itself provides no exit from accelerated expansion. We do not calculate its primordial perturbation spectra here.

\subsection{Nonexact sector: analytic Bianchi-I vacuum}
For the nonexact sector we take the orthonormal coframe
\begin{equation}\label{eq:bianchicoframe}
 e^0=dt,\quad e^1=A(t)dx,\quad e^2=B(t)dy,\quad e^3=C(t)dz,\qquad V=ABC,
\end{equation}
which yields the diagonal Bianchi-I metric $g=\eta_{ab}e^a\otimes e^b$. For practical calculations let us pass to the coordinate frame and choose $\Gamma^0{}_{00}=\dot V/V$, $\Gamma^1{}_{11}=b\ne0$, with other components zero. According to \eqref{eq:frames}, its non-vanishing orthonormal connection 1-forms are
\begin{equation}\label{eq:bianchiomega}
 \omega^0{}_0=\Theta e^0,\quad
 \omega^1{}_1=\frac{b}{A}e^1-H_x e^0,\quad
 \omega^2{}_2=-H_y e^0,\quad \omega^3{}_3=-H_z e^0,
\end{equation}
where $H_x=\dot A/A$, $H_y=\dot B/B$, $H_z=\dot C/C$ and $\Theta=\dot V/V$. Here $\dd e^i=H_i e^{0i}$. The diagonal temporal terms cancel these contributions in $T^i$, while $(b/A)e^1\wedge e^1=0$. Also $\omega^1{}_1=b\dd x-H_x\dd t$ and the other diagonal entries are proportional to $\dd t$, so all of them are closed. The quadratic curvature term vanishes for this diagonal connection. Thus $T^a=0$ and $R^a{}_b=0$. Their trace is $Q=(b/A)e^1=b\,dx$. Hence $W=-b\dd x$, $\ln\det\Hol_x=-bL_x$ and $\LC_\mu W^\mu=0$. In particular the connection equation is obeyed in both ST and GT. The metric field equation reduces to $\Ric_{\mu\nu}=\gamma W_\mu W_\nu$. Defining $H_i=\dot A_i/A_i$, $\Theta=\dot V/V$, with $A_i=(A,B,C)$, yields
\begin{align}
 \dot H_x+\Theta H_x&=\gamma b^2/A^2,\\
 \dot H_y+\Theta H_y&=0,\\
 \dot H_z+\Theta H_z&=0,\\
 H_xH_y+H_yH_z+H_zH_x&=\gamma b^2/(2A^2).
\end{align}
Introduce harmonic time $\dd t=V\dd\tau$, and write $\alpha=\ln A$, $\beta=\ln B$, $\zeta=\ln C$. Primes denote $\tau$ derivatives. The evolution equations become $\alpha''=\gamma b^2e^{2(\beta+\zeta)}$, $\beta''=\zeta''=0$, and the constraint is $\alpha'(\beta'+\zeta')+\beta'\zeta'=\gamma b^2e^{2(\beta+\zeta)}/2$. Let $p,q$ be real constants and $s=p+q$. Since $s=0$ would imply a nonpositive left-hand side and strictly positive right-hand side, $s\ne0$. The general solution in this ansatz is
\begin{align}\label{eq:bianchi}
 A&=A_0\exp\left[-\frac{pq}{s}\tau+\frac{\gamma b^2B_0^2C_0^2}{4s^2}e^{2s\tau}\right],\\
 B&=B_0e^{p\tau},\qquad C=C_0e^{q\tau},\\
 t-t_*&=\int_{\tau_*}^{\tau}A(u)B(u)C(u)\,\dd u.
\end{align}
All constants $A_0,B_0,C_0$ are positive. For clarity, the Riemannian curvature and the reduction to these equations are calculated explicitly in Appendix~\ref{app:curvature}. Substituting \eqref{eq:bianchi}, one has $\beta'=p$, $\zeta'=q$ and
\begin{equation}
 \alpha'=-\frac{pq}{s}+\frac{\gamma b^2 B_0^2 C_0^2}{2s}e^{2s\tau},\qquad
 \alpha''=\gamma b^2 B_0^2 C_0^2 e^{2s\tau}.
\end{equation}
The second derivative gives the longitudinal source. The first yields $s\alpha'+pq=\gamma b^2 B^2C^2/2$. The remaining time-time Ricci equation follows from the sum of the spatial equations and the constraint (see Appendix~\ref{app:curvature}). The effective geometric density is $\rho_W=\gamma b^2/(2\kappa A^2)$. The longitudinal pressure is $p_x=\rho_W$ and the two transverse pressures are $p_y=p_z=-\rho_W$. Writing $\ell_x=AL_x$ for the physical topological length gives
\begin{equation}\label{eq:energy}
 \rho_W=\frac{\gamma}{2\kappa}\frac{(\ln\det\Hol_x)^2}{\ell_x^2}.
\end{equation}
For $p=q=k>0$ the early-time Kasner powers are $(-1/3,2/3,2/3)$. Writing $u=B^2$ for $B=C$ and $\lambda=\gamma b^2/(16k^2)$, one obtains $A=A_*u^{-1/4}e^{\lambda u^2}$, $\dd t=A_*u^{-1/4}e^{\lambda u^2}\dd u/(2k)$. As $u\to0$, the time integral gives $t-t_B\sim (2A_*/3k)u^{3/4}$, hence $A\propto(t-t_B)^{-1/3}$ and $B=C\propto(t-t_B)^{2/3}$. Since $\dd\ln A/\dd u=-1/(4u)+2\lambda u$, the longitudinal scale factor has a minimum at $\lambda u^2=1/8$; this is a directional minimum, not a nonsingular volume bounce. The full evolution is anisotropic and the solution is not proposed as a realistic late-time cosmology.

\result{Canonical vacuum acceleration bound}{res:auto6}
For a homogeneous diagonal Bianchi-I vacuum in the canonical model, nontrivial determinant holonomy implies $\ddot a\le0$ for $a=V^{1/3}$ and $\gamma>0$.
\finishresult
Result~\ref{thm:selection} gives $\F=0$, hence $\Ric_{00}=\gamma W_0^2$. Let $H=\Theta/3$ and $\mathcal S^2=\tfrac12\sum_i(H_i-H)^2$. The identity $\Ric_{00}=-3\ddot a/a-2\mathcal S^2$ gives $\ddot a/a=-2\mathcal S^2/3-\gamma W_0^2/3\le0$.
\par\smallskip
The canonical no-go statement is restricted to the indicated vacuum models. It is not a theorem about arbitrary nonlinear trace actions, a cosmological constant, or matter.

\subsection{Nonlinear example and scope of stability}
We would also like to understand whether the preceding restriction on acceleration survives when the non-metricity trace occurs at higher powers in the Lagrangian. A simple counterexample can be constructed as follows. In the nonexact sector put $P=-K(-X)^m$ for $X<0$, $K>0$, $0<m<1$, and keep $W=-b\dd x$. With $Y=b^2/(2A^2)$ and $f(Y)=-P(-Y)=KY^m$, the effective density is $f/\kappa$, and the pressures are $(2m-1)f/\kappa,-f/\kappa,-f/\kappa$. To solve the equations analytically we set $A=A_0t^p$ and $B=C=B_0t^r$. The nonzero energy density requires $2mp=2$, hence $p=1/m$. Let $f_0=K[b^2/(2A_0^2)]^m$, so $f=f_0/t^2$. Taking the trace of the metric equation for $\F=0$ gives $\Ric_{\mu\nu}=P_XW_\mu W_\nu+(XP_X-P)g_{\mu\nu}$. Since $XP_X=-mf$, the spatial Ricci equations and Hamiltonian constraint give
\begin{align}
 p(p+2r-1)&=(1+m)f_0,\\
 r(p+2r-1)&=(1-m)f_0,\\
 2pr+r^2&=f_0.
\end{align}
Dividing the two spatial equations yields $r=p(1-m)/(1+m)$; division is valid because $f_0>0$ and $0<m<1$. Using the constraint then yields the exact LRS Bianchi-I solution for $t>0$:
\begin{align}
 A&=A_0 t^{1/m},\qquad B=C=B_0t^{(1-m)/[m(1+m)]},\\
 K\left(\frac{b^2}{2A_0^2}\right)^m&=\frac{(3+m)(1-m)}{m^2(1+m)^2}.
\end{align}
For these values $p+2r-1=(1-m)(3+m)/[m(1+m)]$, so both spatial equations hold identically. The temporal equation follows by taking the sum of the spatial equations: $\Ric_{00}t^2=-(3-m)f_0+2(2pr+r^2)=(m-1)f_0$, the required value. Accordingly, the mean scale exponent for this solution is $(3-m)/[3m(1+m)]$. For completeness, in a fixed class take $\delta W=\dd\pi$. At fixed metric the first variation of $X$ is $-W^\mu\partial_\mu\pi$ and its second-order contribution is $-g^{\mu\nu}\partial_\mu\pi\partial_\nu\pi/2$. Taylor expansion of $P$ consequently gives the scalar derivative term at quadratic order,
\begin{equation}
 -\frac{1}{2\kappa}(P_Xg^{\mu\nu}-P_{XX}W^\mu W^\nu)\partial_\mu\pi\,\partial_\nu\pi\,\mu.
\end{equation}
The reduced scalar principal symbol at fixed metric is therefore $P_X g^{\mu\nu}-P_{XX}W^\mu W^\nu$. For our spacelike background,
\begin{equation}
 P_X=KmY^{m-1},\qquad P_X+2XP_{XX}=Km(2m-1)Y^{m-1}.
\end{equation} In the orthonormal frame the symbol has diagonal entries $(-P_X,P_X+2XP_{XX},P_X,P_X)$, and the quadratic action has positive time kinetic and spatial gradient energies if both $P_X>0$ and $P_X+2XP_{XX}>0$. The mean exponent exceeds unity if $3m^2+4m-3<0$. Thus mean acceleration and positive scalar kinetic and gradient coefficients coexist for
\begin{equation}
 \tfrac12<m<\frac{\sqrt{13}-2}{3}.
\end{equation}
This checks only the principal scalar sector, not a full connection Hamiltonian. The normalized shear $\mathcal S^2/(3H^2)=(p-r)^2/(p+2r)^2=[2m/(3-m)]^2$ is nonzero; the function is nonanalytic at $X=0$, and the solution is not a phenomenologically viable isotropic acceleration model. The example is included to delimit the canonical no-go statement, not to claim observational uniqueness.

\subsection{Perturbations changing the holonomy}\label{sec:perturb}
For a smooth family of solutions of the ST orbit equation, choose a fixed base point $p$ and closed cycle $\gamma$. Integrating the connection equation around the cycle gives
\begin{equation}
 \E(p)(e^{-h_\gamma}-1)=0\quad\Longleftrightarrow\quad \E(p)h_\gamma=0.
\end{equation}
The last equivalence uses real periods. The projected global compatibility locus is a union of the $\E(p)=0$ locus and the zero-period locus. At their intersection, let $h_\gamma(\epsilon)=\epsilon h_\gamma^{(1)}+O(\epsilon^2)$ and $\E(p,\epsilon)=\epsilon E^{(1)}+O(\epsilon^2)$. Every twice differentiable family of exact solutions must satisfy
\begin{equation}\label{eq:obstruction}
 h_\gamma^{(1)}E^{(1)}=0\quad\text{for every cycle }\gamma.
\end{equation}
The first-order linearization of the product equation alone imposes no such restriction. Thus there is a necessary second-order global obstruction; we do not claim that every formally permitted pair is a solution of the remaining linearized metric equations or that \eqref{eq:obstruction} exhausts their integrability conditions. For fixed affine-orbit perturbations the periods already remain fixed, so this obstruction concerns comparison of distinct sectors.

On a background with $\bar\E\ne0$, linearizing the connection equation instead gives
\begin{equation}
 \dd\delta\E+\bar W\delta\E+\bar\E\delta W=0,
 \qquad \delta W=-\dd(\delta\E/\bar\E).
\end{equation}
All period perturbations consequently vanish. On a nonexact background $\bar\E=0$, the linearized equation is $(\dd+\bar W)\delta\E=0$, and therefore $\delta\E=0$. These restrictions are global and do not constitute a local degree-of-freedom or Hamiltonian analysis.

\subsubsection{A de Sitter background}\label{sec:nonintegrable}
In order to decide whether the condition \eqref{eq:obstruction} is a genuine obstruction for solutions, rather than only a necessary condition on formal periods, let us consider a particular cosmological background. Consider $P(X)=\gamma X-\Lambda$, with $\gamma>0$ and $\Lambda>0$, no matter, and a regular time interval times $\T^3$. We compare solutions of the interior ST orbit equations, allowing the boundary data and determinant character to vary between sectors. Put
\begin{equation}
 H_0=\sqrt{\Lambda/3},\qquad
 \bar g=-\dd t^2+e^{2H_0t}\delta_{ij}\dd x^i\dd x^j,
 \qquad \bar\Gamma^0{}_{00}=3H_0,
\end{equation}
with all other connection coefficients zero. Then $\bar W=0$, $\bar\F=0$, and $\bar\Ein_{\mu\nu}=-\Lambda\bar g_{\mu\nu}$. The linearized equations are
\begin{equation}\label{eq:dslinear}
 \dd\delta W=0,\qquad \dd\delta\F=0,\qquad
 \delta\F=\gamma\bar\nabla^{\rm LC}_\mu\delta W^\mu,
 \qquad \delta(\Ein_{\mu\nu}+\Lambda g_{\mu\nu})=\delta\F\bar g_{\mu\nu}.
\end{equation}
Here the quadratic stress in $W$ has no linear term. Choose constants $c$ and $h$ and the globally defined perturbations
\begin{equation}\label{eq:dspert}
 \delta W=-\frac{c}{3\gamma H_0}\dd t+\frac{h}{L_x}\dd x,
 \qquad \delta\ln a=-\frac{c}{6H_0}t.
\end{equation}
The divergence of the spatial form is zero and the temporal divergence yields $\delta\F=c$. For the metric perturbation, $\delta H=-c/(6H_0)$ and $\delta\dot H=0$. The linearized time-time and spatial Einstein equations reduce respectively to $6H_0\delta H=-c$ and $-6H_0\delta H=c$ after division by the background spatial metric; the off-diagonal equations vanish. Thus all of \eqref{eq:dslinear} hold.

To check the geometric constraints independently of the field equations, define an off-shell smooth one-parameter family with $a_\epsilon=\exp[(H_0-\epsilon c/(6H_0))t]$ and
\begin{equation}
 \Gamma^0{}_{00}(\epsilon)=3H_0-\frac{\epsilon c}{2H_0}
                  +\frac{\epsilon c}{3\gamma H_0},\qquad
 \Gamma^1{}_{11}(\epsilon)=-\frac{\epsilon h}{L_x},
\end{equation}
all other coefficients being zero. Each connection is smooth, flat and torsion free, and its trace satisfies $W_\epsilon=\epsilon\delta W$ exactly. Hence the proposed first-order fields are tangent to the constrained geometric configuration space, not merely formal independent variations of $g$ and $W$. The period of $\delta W$ around the $x$ cycle is $h$.

\result{Nonintegrable linearized mode}{prop:nonintegrable}
For the background above, if $ch\ne0$, the fields \eqref{eq:dspert} solve the full interior linearized equations, including the linearized flatness and torsion constraints, but cannot be the tangent of any differentiable family of exact solutions of the interior ST orbit equations. Indeed differentiability alone suffices: the product divided by $\epsilon^2$ tends to $ch$.
\finishresult
The explicit construction establishes the linear equations and geometric constraints. Any exact solution family tangent to it would obey \eqref{eq:obstruction} with $E^{(1)}=c$ and $h_x^{(1)}=h$, which contradicts $ch\ne0$.
\par\smallskip
Both quantities are invariant under infinitesimal simultaneous diffeomorphisms around this background, since $\bar W=\bar\F=0$. This is an obstruction when comparing sectors, not a failure of perturbation theory restricted to one fixed determinant character or to one fixed set of affine boundary data. The cosmological constant is explicitly included in this illustrative example; the argument is not a claim of inflation generated by holonomy.

\subsubsection{Two exact families of solutions}\label{sec:branches}
We can make the previous result more precise: the $c$ direction and the $h$ direction separately arise as tangents of exact solution curves. Work on a common regular finite time interval containing $t=0$, allowing the boundary data to change between curves. In the zero-period direction set $W=u(t)\dd t$, $\F=F(t)$. The homogeneous equations for $P=\gamma X-\Lambda$ are
\begin{align}\label{eq:exactbranchode}
 \dot H&=-\gamma u^2/2,& \dot u&=-3Hu-F/\gamma,& \dot F&=-uF,\\
 3H^2&=\Lambda+\gamma u^2/2-F.
\end{align}
To check preservation of the constraint, let $K_0=3H^2-\Lambda-\gamma u^2/2+F$. Direct differentiation gives
\begin{equation}
 \dot K_0=-3\gamma Hu^2-\gamma u(-3Hu-F/\gamma)-uF=0.
\end{equation} Choose
\begin{equation}
 u(0)=-\epsilon c/(3\gamma H_0),\quad F(0)=\epsilon c,\quad
 H(0)=\sqrt{[\Lambda+\gamma u(0)^2/2-F(0)]/3},\quad a(0)=1.
\end{equation}
The root is real for sufficiently small $|\epsilon|$. Smooth ODE existence and dependence on initial data yield an exact family locally in time, and on any prescribed compact subinterval of the regular background for sufficiently small parameters. The connection with $\Gamma^0{}_{00}=3H-u$ and all other components zero realizes $W$. Differentiation at $\epsilon=0$ gives $\delta u=-c/(3\gamma H_0)$, $\delta F=c$, $\delta H=-c/(6H_0)$, and hence the $h=0$ part of \eqref{eq:dspert}.

For the pure-period direction, take $b=-\epsilon h/L_x$, $W=-b\dd x$, $F=0$, and a diagonal locally rotationally symmetric Bianchi-I metric with longitudinal scale $A$ and transverse scale $B=C$. Set $H_x=\dot A/A$, $H_y=\dot B/B$ and $\Theta=H_x+2H_y$. The exact equations are
\begin{align}\label{eq:periodbranchode}
 \dot H_x+\Theta H_x&=\Lambda+\gamma b^2/A^2,\\
 \dot H_y+\Theta H_y&=\Lambda,\\
 2H_xH_y+H_y^2&=\Lambda+\gamma b^2/(2A^2).
\end{align}
Choose $A(0)=B(0)=1$ and $H_x(0)=H_y(0)=\sqrt{[\Lambda+\gamma b^2/2]/3}$. The evolution preserves the constraint: for $K=2H_xH_y+H_y^2-\Lambda-\gamma b^2/(2A^2)$, differentiation yields
\begin{align}
 \dot K={}&2H_y(\Lambda+\gamma b^2/A^2-\Theta H_x)\nonumber\\
 &+2(H_x+H_y)(\Lambda-\Theta H_y)+\gamma b^2 H_x/A^2\nonumber\\
 ={}&-2\Theta K.
\end{align}
Thus $K(t)=K(0)\exp[-2\int_0^t\Theta(s)\dd s]=0$. The smooth solution is even in $b$ by uniqueness, so its metric has zero first derivative in $\epsilon$ at zero. The flat torsion-free connection $\Gamma^0{}_{00}=\Theta$, $\Gamma^1{}_{11}=b$ realizes the desired spatial trace, with $\F=0$. This yields exactly the $c=0$ part of \eqref{eq:dspert}.

In conclusion, two actual tangent directions of the space of interior solutions have a sum which is a solution of the linearized equations but is not itself a tangent of a differentiable exact solution curve when $ch\ne0$. In the two-dimensional family of first-order fields considered here the integrable directions are precisely the two axes. This does not classify all perturbations of the background. The curves compare different affine boundary data and are not both admissible in a single fixed-volume, fixed-holonomy boundary-value problem. This distinction is essential when interpreting the result alongside standard linearization stability in GR \cite{constraintreview}.

\section{Results and discussion}\label{sec:discussion}
In this work we have investigated the relation between global holonomy and the variational formulation of a class of teleparallel gravity theories in which the independent affine connection enters the bulk Lagrangian through the trace of non-metricity. Firstly, we summarized the relevant aspects of metric-affine geometry in the orthonormal coframe and showed that the trace $Q$ is closed when the full curvature vanishes. Although locally one can write $Q$ as the exterior derivative of a scalar, globally the periods of $Q$ may be nonzero. In fact, by virtue of \eqref{eq:period}, these periods are related directly to the determinant of linear holonomy. Notice that this statement concerns the determinant character and not the full affine holonomy.

Then we derived the variational equations by adhering to the geometrical constraints of symmetric and general teleparallel geometry, respectively. An interesting difference appears in the connection equation, see \eqref{eq:st} and \eqref{eq:gt}. In the former geometry, the scalar Euler expression $\E$ can be nonzero only if the trace $Q$ is exact. In the latter geometry, where torsion is not constrained to vanish, it is always zero for the variation under consideration. Thus the difference originates not from a change in the local Lagrangian but from a change in the permitted connection variations. The locally obtained scalar-tensor description and its integration constant are known from Ref.~\cite{bello}; the parallel-volume criterion is likewise known in affine geometry \cite{goldmanhirsch,goldman2022}. Our contribution is to connect these two facts through the variational principle: a nontrivial determinant character excludes the nonzero integration constant, even when the local trace Lagrangian is unchanged.

In order to understand the global origin of this result, we calculated the image of the scalar variations. As given in \eqref{eq:image}, the image has codimension one if the determinant holonomy is trivial and zero if it is nontrivial. This is a statement about scalar primitives generated by compactly supported vector fields; on a connected noncompact interior, where a compactly supported primitive is unique, it is also a statement about their exact 1-form variations. In the former case the missing direction is determined by the parallel volume form $\nu=e^{-\sigma}\mathord{\ast}1$. We have also shown that the finite counterpart of this result can be obtained by adapting the volume-form argument of Moser to the twisted differential $D_W$. The full marked affine monodromy is preserved by that construction. Moreover, the estimate derived from \eqref{eq:singulargen} makes it explicit why a variation available in the nontrivial determinant sector need not have a bounded generator in the limit of the trivial sector. It should not be confused with a physical strong-coupling statement.

There is another geometrical aspect of the variational problem: the normalized affine volume. By comparing the two boundary prescriptions in Section~\ref{sec:volume}, we have found that the condition of fixing the connection on temporal collars does not necessarily fix the developing coordinates at both boundaries. In the exact trace sector the integration constant is the multiplier associated with a fixed affine-volume constraint. Accordingly, it vanishes if variations changing that volume are admitted, provided the stated bulk representative is used. In addition, the flux relation \eqref{eq:flux} shows that it vanishes on a closed compact space-time. These conditions are separate from the local field equations and should not be discarded when interpreting the scalar correspondence globally.

Finally we constructed the trace form explicitly on the six orientable compact flat spatial topologies. Then we obtained some classes of exact vacuum solutions for the chosen non-metricity Lagrangians. The FLRW example illustrates the integration-constant potential in the trivial determinant sector; the nonexact Bianchi-I examples show how a spatial period of the trace can give an anisotropic contribution to the metric field equations. The effective density in \eqref{eq:energy} expresses this contribution in terms of a holonomy period and a physical topological length. These solutions are obtained in fixed sectors with the stated boundary prescriptions; they are not asserted to be realistic cosmological models. We also examined a de Sitter background at the intersection of two global sectors. Although each of two linear perturbations is the tangent of an exact solution curve, their sum is not, due to the global product condition \eqref{eq:obstruction}. This concerns comparison of sectors, and not perturbations restricted to a single fixed set of global boundary data.

In summary, for the specified compactly supported pullback variations, the determinant character of the independent flat connection determines the codimension of the scalar primitive space and, in turn, restricts the allowed dynamical sectors. The finite realization within a fixed affine orbit, the distinction between the two boundary prescriptions for affine volume, and the explicit nonintegrable linearized solution describe consequences of this restriction not contained in the local scalar-tensor correspondence of Ref.~\cite{bello}. This conclusion is independent of the specific cosmological ansatz and holds also for higher-derivative trace functionals for which \eqref{eq:current} is valid. We emphasize that the present results concern the trace projection of the connection, not the full space of flat affine structures or the number of local propagating degrees of freedom. A complete Hamiltonian analysis, more general affine structures and the inclusion of other irreducible sectors of torsion and non-metricity or matter carrying hypermomentum would require further investigation. We leave those issues for future work.

\appendix
\section{Riemannian curvature forms and the cosmological equations}\label{app:curvature}
In order to give the intermediate geometrical steps used in Section~\ref{sec:cosmo}, let us take $e^0=\dd t$, $e^i=A_i(t)\dd x^i$ (no sum on $i$), with $A_i>0$. In the orthonormal frame $\dd e^i=H_i e^{0i}$ where $H_i=\dot A_i/A_i$. The torsion-free and metric-compatible connection is determined by
\begin{equation}
 \widetilde\omega^i{}_0=H_i e^i,\qquad
 \widetilde\omega^0{}_i=H_i e^i,\qquad
 \widetilde\omega^i{}_j=\widetilde\omega^0{}_0=0.
\end{equation}
The equal signs between the two mixed components follow from the Lorentzian signature. In fact $\dd e^i+\widetilde\omega^i{}_0\wedge e^0=0$ and $\widetilde\omega_{ab}=-\widetilde\omega_{ba}$. Accordingly, by the last Cartan equation we obtain the nonzero curvature 2-forms (no sum over the displayed free indices)
\begin{subequations}
\begin{align}
 \widetilde R^i{}_0=\widetilde R^0{}_i&=(\dot H_i+H_i^2)e^{0i},\\
 \widetilde R^i{}_j&=H_i H_j e^{ij}\qquad (i\ne j).
\end{align}
\end{subequations}
For example, $\dd(H_i e^i)=(\dot H_i+H_i^2)e^{0i}$ and the second equation follows from $\widetilde\omega^i{}_0\wedge\widetilde\omega^0{}_j$. Contraction of the curvature forms, $\widetilde{\mathrm{Ric}}_b=\iota_a\widetilde R^a{}_b=\Ric_{bd}e^d$, gives
\begin{align}
 \Ric_{00}&=-\sum_i(\dot H_i+H_i^2),\\
 \Ric_{ii}&=\dot H_i+\Theta H_i,\qquad \Ric_{ab}=0\quad(a\ne b),\\
 \Ric&=2\dot\Theta+\sum_i H_i^2+\Theta^2,
 \qquad \Theta=\sum_i H_i.
\end{align}
Thus
\begin{equation}
 \Ein_{00}=\frac12\left(\Theta^2-\sum_i H_i^2\right)
 =\sum_{i<j}H_iH_j,\qquad
 \Ein_{ii}=\dot H_i+\Theta H_i-\frac12\Ric.
\end{equation}
The indices in these equations are orthonormal indices. In the isotropic case $H_i=H$ these expressions become $\Ein_{00}=3H^2$ and $\Ein_{ii}=-2\dot H-3H^2$. The divergence of $W=u(t)e^0+w_i(t)\dd x^i$ is $\LC_\mu W^\mu=-V^{-1}\partial_t(Vu)$ for a homogeneous field, with $V=\prod_i A_i$. Closure requires $\dot w_i=0$. In particular, when $u=\dot\sigma$ we recover the third equation of \eqref{eq:flrwode}. For a purely spatial trace $W=-b\dd x$, the divergence vanishes; the non-metricity source has no off-diagonal components.

For the canonical nonexact vacuum the three spatial Ricci equations have sum $\dot\Theta+\Theta^2=\gamma b^2/A^2$. Since the constraint is $2\sum_{i<j}H_iH_j=\gamma b^2/A^2$, it follows that $\dot\Theta+\sum_i H_i^2=0$, i.e. $\Ric_{00}=0$. With $\dd t=V\dd\tau$ and $\alpha_i=\ln A_i$, one has $H_i=\alpha_i'/V$ and
\begin{equation}
 \dot H_i+\Theta H_i=\frac{\alpha_i''}{V^2},\qquad
 V^2\Ein_{00}=\sum_{i<j}\alpha_i'\alpha_j'.
\end{equation}
This establishes the harmonic-time reduction in Section~\ref{sec:cosmo} without imposing an additional equation or invoking a computer algebra calculation. Finally $a=V^{1/3}$ and $H=\dot a/a$ give $\sum_i H_i^2=3H^2+2\mathcal S^2$, so $\Ric_{00}=-3\ddot a/a-2\mathcal S^2$, as used in the canonical acceleration bound.

\section*{Data availability statement}
No new experimental or observational data were created or analysed in this theoretical study. All analytical results needed for the arguments are contained in the article.


\begin{thebibliography}{99}
\bibitem{trinity} J Beltr\'an Jim\'enez, L Heisenberg and T S Koivisto, The geometrical trinity of gravity, \emph{Universe} \textbf{5}, 173 (2019), \href{https://doi.org/10.3390/universe5070173}{doi:10.3390/universe5070173}.
\bibitem{coincident} J Beltr\'an Jim\'enez, L Heisenberg and T Koivisto, Coincident general relativity, \emph{Phys. Rev. D} \textbf{98}, 044048 (2018), \href{https://doi.org/10.1103/PhysRevD.98.044048}{doi:10.1103/PhysRevD.98.044048}.
\bibitem{general} J Beltr\'an Jim\'enez, L Heisenberg, D Iosifidis, A Jim\'enez-Cano and T S Koivisto, General teleparallel quadratic gravity, \emph{Phys. Lett. B} \textbf{805}, 135422 (2020), \href{https://doi.org/10.1016/j.physletb.2020.135422}{doi:10.1016/j.physletb.2020.135422}.
\bibitem{jarv} L J\"arv and P Kuusk, Conventionalism, cosmology and teleparallel gravity, \emph{Universe} \textbf{10}, 1 (2024), \href{https://doi.org/10.3390/universe10010001}{doi:10.3390/universe10010001}.
\bibitem{mulder} R A Mulder, Is the geometric trinity of gravity a genuine case of underdetermination?, \emph{Philosophy of Science} (2026), \href{https://doi.org/10.1017/psa.2026.10230}{doi:10.1017/psa.2026.10230}.
\bibitem{hohmann} M Hohmann, Variational principles in teleparallel gravity theories, \emph{Universe} \textbf{7}, 114 (2021), \href{https://doi.org/10.3390/universe7050114}{doi:10.3390/universe7050114}.
\bibitem{bello} A G Bello-Morales, J Beltr\'an Jim\'enez, A Jim\'enez Cano, T S Koivisto and A L Maroto, A class of ghost-free theories in symmetric teleparallel geometry, \emph{JHEP} \textbf{12}, 146 (2024), \href{https://doi.org/10.1007/JHEP12(2024)146}{doi:10.1007/JHEP12(2024)146}.
\bibitem{lopez2011} J J Lopez-Villarejo, TransverseDiff gravity is to scalar-tensor as unimodular gravity is to General Relativity, \emph{JCAP} \textbf{11}, 002 (2011), \href{https://doi.org/10.1088/1475-7516/2011/11/002}{doi:10.1088/1475-7516/2011/11/002}.
\bibitem{golovnev} A Golovnev, S Klimova, A N Semenova and V P Vandeev, Weak gravity limit in newer general relativity, \emph{Universe} \textbf{11}, 149 (2025), \href{https://doi.org/10.3390/universe11050149}{doi:10.3390/universe11050149}.
\bibitem{ganz} A Ganz and M Spinelli, Ghost instabilities and strong coupling in quadratic non-metricity theories, \emph{JCAP} \textbf{05}, 104 (2026), \href{https://doi.org/10.1088/1475-7516/2026/05/104}{doi:10.1088/1475-7516/2026/05/104}.
\bibitem{pala2021} C Pala, E Kok, O Sert and M Adak, A modified gravity model coupled to a Dirac field in 2D space-times with quadratic nonmetricity and curvature, \emph{Int. J. Geom. Methods Mod. Phys.} \textbf{19}, 2250045 (2022), \href{https://doi.org/10.1142/S0219887822500451}{doi:10.1142/S0219887822500451}.
\bibitem{adak2025} M Adak, T Dereli, E Kok and O Sert, Reformulation of continuum defects in terms of the general teleparallel geometry in the language of exterior algebra, \emph{Int. J. Theor. Phys.} \textbf{64}, 99 (2025), \href{https://doi.org/10.1007/s10773-025-05962-2}{doi:10.1007/s10773-025-05962-2}.
\bibitem{goldmanhirsch} W Goldman and M W Hirsch, The radiance obstruction and parallel forms on affine manifolds, \emph{Trans. Amer. Math. Soc.} \textbf{286}, 629--649 (1984), \href{https://doi.org/10.1090/S0002-9947-1984-0760977-7}{doi:10.1090/S0002-9947-1984-0760977-7}.
\bibitem{goldman2022} W M Goldman, \emph{Geometric Structures on Manifolds}, Graduate Studies in Mathematics \textbf{227} (American Mathematical Society, 2022).
\bibitem{bott} R Bott and L W Tu, \emph{Differential Forms in Algebraic Topology}, Graduate Texts in Mathematics \textbf{82} (Springer, 1982), \href{https://doi.org/10.1007/978-1-4757-3951-0}{doi:10.1007/978-1-4757-3951-0}.
\bibitem{hatcher} A Hatcher, \emph{Algebraic Topology} (Cambridge University Press, 2002), Chapter 3 and Section 3.H, \url{https://pi.math.cornell.edu/~hatcher/AT/ATpage.html}.
\bibitem{moser} J Moser, On the volume elements on a manifold, \emph{Trans. Amer. Math. Soc.} \textbf{120}, 286--294 (1965), \href{https://doi.org/10.1090/S0002-9947-1965-0182927-5}{doi:10.1090/S0002-9947-1965-0182927-5}.
\bibitem{henneaux} M Henneaux and C Teitelboim, The cosmological constant and general covariance, \emph{Phys. Lett. B} \textbf{222}, 195--199 (1989), \href{https://doi.org/10.1016/0370-2693(89)91251-3}{doi:10.1016/0370-2693(89)91251-3}.
\bibitem{platycosms} J H Conway and J P Rossetti, Describing the platycosms (2003), \href{https://arxiv.org/abs/math/0311476}{arXiv:math/0311476}.
\bibitem{moroianu2021} A Moroianu and M Pilca, Closed 1-forms and twisted cohomology, \emph{J. Geom. Anal.} \textbf{31}, 8334--8346 (2021), \href{https://doi.org/10.1007/s12220-020-00595-9}{doi:10.1007/s12220-020-00595-9}.
\bibitem{hohmanncosmo} M Hohmann, General covariant symmetric teleparallel cosmology, \emph{Phys. Rev. D} \textbf{104}, 124077 (2021), \href{https://doi.org/10.1103/PhysRevD.104.124077}{doi:10.1103/PhysRevD.104.124077}.
\bibitem{heisenbergcosmo} L Heisenberg, M Hohmann and S Kuhn, Homogeneous and isotropic cosmology in general teleparallel gravity, \emph{Eur. Phys. J. C} \textbf{83}, 315 (2023), \href{https://doi.org/10.1140/epjc/s10052-023-11462-6}{doi:10.1140/epjc/s10052-023-11462-6}.
\bibitem{normann} B D Normann, S Hervik, A Ricciardone and M Thorsrud, Bianchi cosmologies with $p$-form gauge fields, \emph{Class. Quantum Grav.} \textbf{35}, 095004 (2018), \href{https://doi.org/10.1088/1361-6382/aab3a7}{doi:10.1088/1361-6382/aab3a7}.
\bibitem{orjuela} B Orjuela-Quintana and J Beltr\'an Jim\'enez, Horndeski in motion, \emph{JCAP} \textbf{04}, 051 (2025), \href{https://doi.org/10.1088/1475-7516/2025/04/051}{doi:10.1088/1475-7516/2025/04/051}.
\bibitem{constraintreview} A Carlotto, The general relativistic constraint equations, \emph{Living Rev. Relativ.} \textbf{24}, 2 (2021), \href{https://doi.org/10.1007/s41114-020-00030-z}{doi:10.1007/s41114-020-00030-z}.
\end{thebibliography}
\end{document}